\documentclass{article}
\usepackage{graphicx}
\usepackage[numbers]{natbib}
\usepackage{color}
\usepackage[margin=0.75in]{geometry}
\usepackage{amsmath, amsthm, amssymb}
\usepackage{float}

\newtheorem{lemma}{Lemma}
\newtheorem{theorem}{Theorem}

\newtheorem{corollary}{Corollary}[theorem]

\newcommand{\bp}{\begin{proof}}
\newcommand{\ep}{\end{proof}}
\newcommand{\bt}{\begin{theorem}}
\newcommand{\et}{\end{theorem}}
\newcommand{\beq}{\begin{equation}}
\newcommand{\eeq}{\end{equation}}

\title{Non-Equilibrium Generative Mechanics of Earthquake Networks}
\author{Mrinal S. Dursun}
\date{}

\begin{document}
\maketitle
\begin{abstract}
Earthquake networks exhibit scale-free and small-world topologies, yet standard continuous-time seismological models remain analytically intractable for deriving exact macroscopic topological bounds. To bridge this gap, we introduce the $AS(N,\alpha)$ model, a discrete non-equilibrium generative network that captures the stochastic mechanism of tectonic stress into a single tuning parameter $\alpha$ that represents the ratio of spontaneous uniform mainshocks to history-dependent preferential aftershocks. Using mean-field continuum approximations, we show that $\alpha$ continuously interpolates the system between uniform randomness and pure preferential attachment, thereby guaranteeing a stationary scale-free state. By evaluating the generative sequence under an adiabatic limit, we show that the system operates as a quasi-stationary Markov chain and identify an asymptotic regime shift at the critical threshold $\alpha_c=0.5$. As preferential aftershocks dominate ($\alpha < 0.5$), the network undergoes a structural rupture from standard small-world logarithmic scaling into an ultra-small-world regime characterized by sub-logarithmic path lengths and elevated global clustering.
\end{abstract}

\section{Introduction}
The architecture of complex systems is often best understood through the dual lenses of network theory and non-equilibrium statistical mechanics \cite{Newman2003,AlbertBarabasi2002}. Over the last few decades, several foundational generative models have provided profound insights into the topological evolution of these systems. For example, the Erdős-Rényi (ER) model \cite{ErdosRenyi1959} established the baseline for pure stochastic uniformity, the Watts-Strogatz (WS) model \cite{WattsStrogatz1998} demonstrated the emergence of `small-world' clustering, and the Barabási-Albert (BA) model \cite{BarabasiAlbert1999,Bollobas2001} explained how preferential attachment gives rise to scale-free networks \citep{boccaletti2006complex}. Nevertheless, many real-world systems are open driven systems that exhibit hybrid dynamical behaviors that resist clean categorization into purely random or purely preferential regimes. A prominent example of such hybrid non-equilibrium dynamic is found in seismology.

While some approaches map seismic networks using continuous spatiotemporal distance metrics \citep{BaiesiPaczuski2004}, which have been shown to be based on a dataset-dependent scaling \cite{carbone2005unified}, Abe and Suzuki \citep{AbeSuzuki2004} introduced a pioneering methodology for analyzing seismicity by mapping continuous spatiotemporal earthquake data into a discrete complex network. Their empirical algorithm partitions a geographic region into a lattice of cells (vertices), and an undirected edge is drawn between two cells if consecutive seismic events occur within them. When applying this framework to real-world data from California, Japan, and Iran, they discovered that earthquake networks consistently exhibit both scale-free degree distributions ($P(k) \sim k^{-\gamma}$) and small-world path lengths \citep{AbeSuzuki2004,ChungLu2002,abe2004small,abe2006complex}.

Physically, these topological properties are driven by the mechanics of tectonic stress \cite{Bak2002}, which exhibits critical phenomena such as spontaneous background events (mainshocks) combined with localized and history-dependent cascades (aftershocks) \cite{Utsu1995,de2016statistical}. This creates a network memory where active fault lines function as highly connected `hubs'.

While the empirical properties of earthquake networks are well-documented, formalizing a generative mathematical model to derive these properties remains a challenge. Standard seismological models, such as the Epidemic-Type Aftershock Sequence (ETAS) \cite{Ogata1988,HelmstetterSornette2002} or spatial Hawkes processes \citep{Hawkes1971}, accurately capture the statistical continuous-time data of earthquakes \citep{Corral2004}. However, because these standard models are embedded in continuous space and time and are governed by heavy-tailed memory kernels, they remain analytically intractable for deriving exact macroscopic topological bounds. To bridge the gap between empirical observation and statistical mechanics, a mathematically tractable baseline would be desirable. Analogous to models in statistical physics that abstract away microscopic complexities to reveal universal critical phenomena \cite{boccaletti2006complex}, we seek a discrete non-equilibrium model that isolates the core stochastic mechanism of tectonic stress that is capable of recreating spontaneous mainshocks and preferential aftershocks. Strictly speaking, whether real-world seismicity is governed by fundamental stochasticity or highly nonlinear deterministic chaos remains a debated problem \citep{huang1990earthquakes,gualandi2020predictable,gualandi2023deterministic}. While the appearance of empirical scale-free distributions does in no way definitively prove a stochastic origin, using a probabilistic framework allows us to isolate and model the macroscopic network features effectively.

In this paper, we propose the $AS(N,\alpha)$ model: a discrete, time-inhomogeneous generative graph sequence designed with the goal of mathematically formalizing the Abe-Suzuki network family. By abstracting away the geometric embedding and continuous temporal decay, we isolate a single probability parameter, $\alpha \in [0,1]$, which governs the ratio of uniformly random events to degree-proportional preferential returns. We demonstrate that this simplified stochastic mechanism is sufficient to mathematically guarantee the emergence of scale-free topologies and topological `phase transitions'.

\section{Definition of the $AS(N, \alpha)$ Model}
To isolate the core dynamics of seismological networks, we abstract away the continuous temporal decay and spatial embedding inherent to the Abe-Suzuki method. We define the $AS(N, \alpha)$ model to be a discrete, generative graph sequence driven by a mixture of uniform random selection and degree-based preferential return. The model describes a sequence of discrete events occurring on a fixed set of vertices, where the temporal order of events dictates the topological structure of the resulting graph
\citep{krapivsky2000connectivity}. 

It is known that empirically constructed earthquake networks are highly sensitive to spatial discretization; the chosen cell size dictates the total active node count $N$ and can artificially alter network density \citep{barthelemy2011spatial}.

The $AS(N,\alpha)$ framework deliberately bypasses this grid-dependency by treating $N$ as an intrinsic parameter. This assumes the network operates at a scale-invariant spatial partition and allows us to isolate the topological effects of the generative mechanics independent of localized geographic meshing.

We let $V$ be a static set of $N$ vertices, such that $|V| = N$. Let time be discrete and indexed by $t \in \mathbb{N}$. The graph at time $T$ is initially generated as a directed sequence representing temporal causality. However, because standard Abe-Suzuki methodologies ignore directionality when evaluating scale-free and small-world properties, we project this sequence into an undirected, unweighted network $G_{T}=(V,E_{T})$ for all subsequent macroscopic analysis, as the scale-invariant topologies of these networks are robust regardless of edge directionality \citep{abe2005scale}. We define the evolution of the network through a sequence of random variables $\mathcal{S} = \{X_1, X_2, \dots, X_T\}$, where $X_t \in V$ represents the vertex at which the $t$-th event occurs. The graph at time $T$ is defined as an undirected network $G_T = (V, E_T)$.
The main principle of the Abe-Suzuki methodology is that consecutive temporal events imply a physical causal link. Therefore, the edge set $E_T$ is constructed by drawing edges between sequentially occurring events
\beq
E_T = \{(X_{t-1}, X_t) \mid 1 < t \le T\}.
\eeq

Let $k_v(t)$ denote the degree of vertex $v$ at time $t$. We note that self-loops $(X_{t-1} = X_t)$ are permitted as they represent consecutive events occurring at the exact same geographic location. Furthermore, because multiple edges can form between the same two vertices over time, $G_T$ is formally a multigraph, though standard topological metrics can be applied by reducing it to a simple graph or analyzing it as a weighted network where edge multiplicity equals weight \citep{barrat2004weighted,barrat2004architecture}. Therefore, we'll say that $G_T$ is formally constructed as a multigraph with self-loops. The temporal evolution of this multigraph will be analyzed in by considering its degree distribution. However, to evaluate classical macroscopic properties like average path length and global clustering, standard topological metrics will be computed by reducing the final temporal state $G_T$ into a simple, unweighted graph.

To prevent undefined behavior in the preferential attachment mechanism at time $t=1$ (when all degrees are zero), the sequence must be initialized. The first two events, $X_1$ and $X_2$, are chosen uniformly at random from $V$. At time $t=2$, the initial edge $(X_1, X_2)$ is formed. The sum of all degrees in the network is thus deterministic for any time $t \ge 2$
\beq
\sum_{i \in V} k_i(t) = 2(t - 1).
\label{eq:sum_degree}
\eeq

For all $t > 2$, the location of the next event $X_t$ is determined by a stochastic mixture model governed by a single tuning parameter, $\alpha \in [0, 1]$. Physically, the parameter $\alpha$ is not merely a topological tuning parameter, but serves as a proxy for the seismic triggering ratio within a fault system. It represents the balance between background seismicity (driven by steady tectonic loading and modeled as uniform random attachment) and clustered aftershock sequences (driven by local stress transfer and modeled as preferential return). By sweeping $\alpha$, the $AS(N,\alpha)$ framework can theoretically capture varying tectonic environments ranging from swarms dominated by fluid injection to regions characterized by independent, uncorrelated mainshocks.
The transition probability $P(X_t = v)$ depends on the network's current degree distribution and is given by
\beq
P(X_t = v) = \alpha \left( \frac{1}{N} \right) + (1 - \alpha) \left( \frac{k_v(t-1)}{2(t-2)} \right).
\eeq
We highlight that standard preferential attachment, as used here, inherently assumes infinite memory. This contrasts to physical fault networks that experience stress relaxation leading to fading memory, or `node aging' \citep{dorogovtsev2000evolution}. Consequently, the $AS(N,\alpha)$ model represents the upper topological bound of network cohesion. It provides the unconstrained theoretical baseline against which future models that incorporate temporal decay kernels can be evaluated.
We also note that at the current step $t$, the preferential probability depends on the network state at step $t-1$. Therefore, following Eq. (\ref{eq:sum_degree}), the normalizing total degree sum evaluates to $\sum_{i \in V} k_i(t-1) = 2(t-2)$. The transition probability captures the two competing physical phenomena of seismological networks, spontaneous mainshocks and clustered aftershocks. For the mainshock, with probability $\alpha$, the system generates a spontaneous, history-independent event. The vertex is chosen with a uniform probability $1/N$, analogous to an Erdős-Rényi random graph process.
For the aftershock, with probability $1 - \alpha$, the system generates a history-dependent event. The vertex is chosen with a probability proportional to its current degree. This mechanism acts as a topological proxy for localized physical stress: vertices that have been highly active in the past are significantly more likely to host future events.

By varying the parameter $\alpha$, the $AS(N, \alpha)$ model interpolates between a pure random walk on a complete graph (when $\alpha = 1$) and a preferential attachment sequence (when $\alpha = 0$). This interpolation models the physical system as a dynamic mixture of uniform excitation and localized topological trapping, a stochastic framework established in non-equilibrium generative networks \citep{saramaki2004scale}.

\section{Non-Equilibrium Topological Evolution}
To understand the topological evolution of the active subgraph, we will treat the $AS(N,\alpha)$ generative sequence as a non-equilibrium growth process. We classify this generative sequence as a non-equilibrium process because it does not the conditions of detailed balance. The continuous injection of new events, which represent the continuous loading of tectonic stress, creates a growing state space and time-inhomogeneous transition probabilities. Because the network topology evolves directionally, time-reversal symmetry is broken and prevents the system from relaxing into a time-reversible steady state.
Let us first consider the discrete finite-size dynamics of the network.
At each discrete time step $t$, a single event $X_t$ occurs, and an undirected edge is formed between the current and previous event, $(X_{t-1}, X_t)$. Therefore, the degree evolution of an individual vertex $i$ is given by through discrete integer jumps governed by the finite-size master equation
\beq
k_i(t) = k_i(t-1) + I_t(i) + I_{t-1}(i)
\eeq
where $I_t(i)$ is a binary indicator variable following a Bernoulli distribution, $I_t(i) \sim \text{Bernoulli}(P(X_t=i))$. This discrete formulation captures the stochastic fluctuations present in real-world seismicity, where localized faults experience sudden, jagged bursts of activity rather than continuous growth.
To transition from this noisy microscopic view to a macroscopic topological bound, we take the expectation over these stochastic fluctuations.Using the fact that in the quasi-stationary sequence, the probability of selecting $i$ at $t$ and $t-1$ are effectively equivalent, the expected rate of degree change equals twice the transition probability
\beq
\mathbb{E}[\Delta k_i(t)] = 2 \left( \frac{\alpha}{N} + (1-\alpha)\frac{k_i(t-1)}{2(t-2)} \right).
\eeq
This finite-size expected value illustrates how structural corrections arise in constrained empirical grids, where background seismicity ($\alpha N^{-1}$) contributes to the baseline degree densification.
We now apply a mean-field continuum approximation by assuming the spatial grid $V$ is sufficiently large ($N \to \infty$, the sparse spatial regime) such that the uniform mainshock contribution $\alpha N^{-1} \to 0$ for any specific individual vertex. Additionally, for large observation times ($t \gg 1$), we can approximate $2(t-2) \approx 2t$ and treat time as a continuous variable.
Under this thermodynamic limit, the finite-size stochastic equation changes to a continuous differential equation given by
\begin{equation} \frac{\partial k_i}{\partial t} = (1-\alpha)\frac{k_i(t)}{t}.
\label{eq:4degree}
\end{equation}
Integrating this equation from the vertex's initial activation time $t_i$, gives the degree evolution
\beq
k_{i}(t) = \left( \frac{t}{t_{i}} \right)^{1-\alpha}.
\eeq

Because background mainshocks activate new spatial nodes uniformly, the activation times $t_i$ are distributed uniformly across the interval $[0, t]$. Evaluating the probability density of these activation times against the deterministic growth rate gives a stationary scale-free degree distribution $P(k) \sim k^{-\gamma}$, where the scaling exponent is governed by the mainshock-to-aftershock ratio
\beq
\gamma = \frac{2-\alpha}{1-\alpha}.
\eeq
As the system approaches the preferential limit ($\alpha \rightarrow 0$), it converges to an ultra-scale-free state ($\gamma \rightarrow 2$). On the other hand, in the uniform limit ($\alpha \rightarrow 1$), the power-law collapses into the homogeneous distribution expected of an Erdős-Rényi process. This continuous interpolation implies a critical threshold at $\alpha = 0.5$, where the scale-free exponent crosses $\gamma = 3$. This boundary is known to trigger structural shifts in network diameter and is recognized as an asymptotic crossover in the second moment of the degree distribution \citep{dorogovtsev2002evolution}.

\begin{figure}
\centering
\noindent\includegraphics{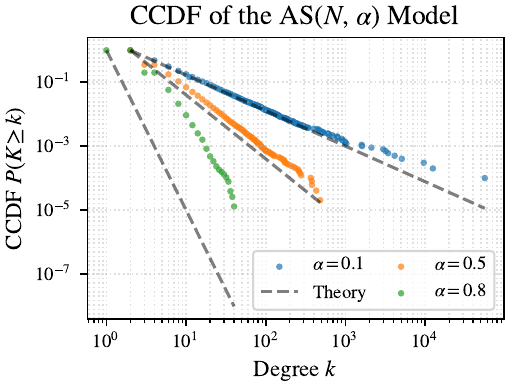}
\caption{Scale-free emergence and structural cutoffs of the $AS(N,\alpha)$ model. The complementary cumulative distribution function (CCDF) of the active subgraph's degree distribution is plotted for $T=10^5$. The data aligns with the theoretical continuum approximation (dashed lines). The drop-offs at high degrees highlight the finite-size structural cutoffs $k_{\max} \sim T^{1/(\gamma-1)}$. As mainshock probability $\alpha$ increases, the system transitions from an ultra-scale-free regime ($\alpha=0.1$) to the Barabási-Albert limit ($\alpha=0.5$), and ultimately towards a uniform random distribution ($\alpha=0.8$).}
\label{CCDF}
\end{figure}

Before exploring this topological crossover, we first physically validate the continuum approximation of the degree distribution by simulating the $AS(N,\alpha)$ model in the sparse spatial regime with a static grid size capped at $N=10^6$ vertices. The temporal sequence was simulated for $T=10^5$ steps. To map the parameter space, the model was instantiated across multiple values of the mainshock probability $\alpha \in \{0.1, 0.5, 0.8\}$, representing regimes dominated by aftershocks, balanced regimes, and regimes dominated by background mainshocks, respectively. For each value of $\alpha$, the empirical degree distribution of the resulting multigraph was extracted. To mitigate finite-size noise in the high-degree tail, we plotted the complementary cumulative distribution function (CCDF) on logarithmic axes. By the standard properties of the CCDF, if a probability density function follows a power-law exponent of $\gamma$, its cumulative distribution scales with an exponent of $\gamma - 1$. As shown in Figure \ref{CCDF}, the empirical data aligns with the theoretical predictions for the initial part of the network's growth.

While the mean-field continuum approximation assumes an infinite time horizon ($T \rightarrow \infty$), our simulations operate in a finite temporal window ($T=10^5$). In any finite scale-free network, the maximum expected degree, $k_{\max}$, is inherently bounded by a structural cutoff that scales according to the inverse of the cumulative exponent \cite{boguna2004cut}
\beq
k_{\max} \sim T^{\frac{1}{\gamma-1}}.
\eeq
Because the mainshock parameter $\alpha$ determines $\gamma$, it controls the onset of this finite-size effect and explains the distinct drop-offs observed in Figure \ref{CCDF}. The empirical curves delineate three distinct regimes:
\begin{itemize}
    \item The Ultra-Scale-Free regime ($\alpha = 0.1$) \\
    Strong spatial memory lets $\gamma \approx 2.11$ while the cutoff scales as roughly $T^{1/1.11}$. Because $k_{\max}$ exceeds 20,000, the data closely follows the theoretical line without hitting the finite-size boundary.
    \item The Barabási-Albert limit ($\alpha = 0.5$)\\
    The theoretical exponent converges to $\gamma = 3$, meaning $k_{\max}$ scales with the square root of time ($\sqrt{T}$). For $T=10^5$, this forces a cutoff near $k \approx 300$, that maps directly to the exponential drop-off observed in the simulations.
    \item The Mainshock-Dominated regime ($\alpha = 0.8$)\\
    Uniform mainshocks overpower the preferential return mechanism, giving an exponent of $\gamma = 6$. The maximum degree is constrained to the fifth root of $T$, resulting in a sharp structural cutoff at approximately $k = 10$.
\end{itemize}

We highlight that while the bounds of this asymptotic regime shift are formally defined in the thermodynamic limit ($T \to \infty$), the transition remains relevant for empirical seismology. For finite event catalogs typical of regional fault zones ($T \sim 10^4$ to $10^5$ events), finite-size effects introduce a pre-asymptotic crossover. Because finite event catalogs operate far below the thermodynamic limit, finite-size effects will smear the theoretical boundary into a slow pre-asymptotic crossover. Moreover, rather than a sharp structural rupture at exactly $\alpha_c = 0.5$, the empirical data at finite scales exhibit a smooth transition that trends toward the asymptotic limits \citep{dorogovtsev2008critical}.

\section{Stability and Memory}
To characterize the system and examine its temporal dynamics, we now focus on the dynamical behavior of the event sequence itself. We treat the generative event sequence $\mathcal{S}=\{X_1, X_2, \dots\}$ as a stochastic process on the state space $V$. 
Because the transition probability to a vertex $v$ depends on its evolving degree $k_v(t)$, the sequence constitutes a time-inhomogeneous interacting particle system. To analyze the stationary dynamics, we use an adiabatic approximation. This approximation is necessary to decouple the rapid microscopic timescale of individual, localized seismic events from the slow macroscopic timescale of the network's overall scale-free densification.

Let us consider the network at a macroscopic time $T \gg 1$, where the degree distribution has already converged to the scale-free topology. Over a microscopic observation window $\Delta t \ll T$, the macroscopic degrees $k_v(T)$ remain effectively constant.

The sequence of events during this window can thus be modeled as a time-homogeneous Markov chain, a standard analytic framework for resolving the dynamical behavior of interacting particle systems on complex topologies \citep{barrat2008dynamical}.

This adiabatic assumption requires a quasi-stationary event rate, which holds effectively during periods of standard background seismicity and the late-stage tail of Omori decay \citep{Ogata1988}. We acknowledge that this assumption temporarily breaks down in the immediate non-stationary aftermath of a major mainshock, where extreme temporal clustering dominates. Consequently, this Markov chain framework, as employed here, is designed to model the long-term topological evolution of the fault system and smooth out over short-term, localized non-stationarities.

The probability of transitioning from an event at vertex $u$ to an event at vertex $v$ is independent of the current state $u$. It depends entirely on the global mainshock rate and the degree of $v$
\beq
P_{uv} = P(X_{T+1}=v \mid X_T=u) = \frac{\alpha}{N} + (1-\alpha)\frac{k_v(T)}{2T}.
\eeq
Because the transition probability to $v$ is independent of the origin state $u$, the sequence of events in the quasi-stationary limit reduces to an independent and identically distributed (i.i.d.) random process. Consequently, the return time $\tau_v$ to any active vertex follows a geometric distribution with an expected value governed by the stationary probability
\beq
\mathbb{E}[\tau_v] = \left( \frac{\alpha}{N} + (1-\alpha)\frac{k_v(T)}{2T} \right)^{-1}.
\eeq

(A proof of the quasi-stationary Markov chain's irreducibility, aperiodicity, and global balance is provided in Appendix A).
As shown in Figure 2, the empirical return times extracted from the simulations map to this theoretical geometric distribution, thereby validating the adiabatic assumption.

Because the macroscopic degree $k_v(T)$ follows a heavy-tailed power-law distribution, a small fraction of highly connected hubs possess degrees scaling as $k_v(T) \sim \mathcal{O}(T)$.
For these hubs, the stationary probability $\pi_v$ is large and makes the expected return time $\mathbb{E}[\tau_v]$ very short \cite{noh2004random}. The sequence repeatedly transitions into these hubs and subsequently drive the aftershock cascades observed in empirical fault networks \cite{Utsu1995}. On the other hand, for a peripheral vertex where $k_v \sim \mathcal{O}(1)$, the return time is dominated by the uniform mainshock rate. This implies that it will rarely be visited by the sequence. This disparity showcases the model’s capacity to generate the macroscopic topological memory characteristic of active tectonic fault lines.
\begin{figure}
\centering
\noindent\includegraphics{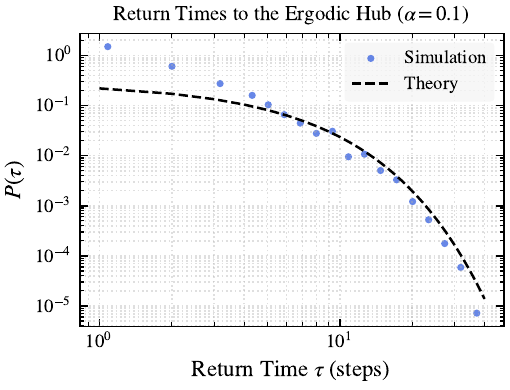}
\caption{
Metastability and geometric return times to an ergodic hub. Empirical validation of the temporal dynamics for a heavily localized hub at $\alpha=0.1$. By decoupling the rapid microscopic events from the macroscopic densification via an adiabatic approximation, the return times $\tau$ map to a geometric distribution (dashed line). 
}
\label{Fig2}
\end{figure}

\section{Asymptotic regime shift}
A defining characteristic of real-world seismological networks is the topological accumulation of stress, analogous to the `small-world' property in network science. We establish the topological compactness of the $AS(N,\alpha)$ model by analyzing the asymptotic boundaries of the mainshock parameter $\alpha$. 
In essence, the generative mechanism is a linear superposition of uniform random selection and preferential return. Because preferential returns disproportionately attach new edges to high-betweenness hubs, they function as efficient topological shortcuts. 
Therefore, increasing the aftershock probability $(1-\alpha)$ compresses the network diameter. (a heuristic argument via stochastic bounding is detailed in Appendix B).

This compression reveals an asymptotic regime change within the network \cite{dorogovtsev2008critical}. By bounding the $AS(N,\alpha)$ generative mechanism between the pure random walk limit ($\alpha \rightarrow 1$) and the preferential limit ($\alpha \rightarrow 0$), we identify two distinct spatial regimes:

\begin{enumerate}
\item The Small-World phase ($\alpha \ge 0.5$): The uniform mainshocks prevent massive hub monopolization, relaxing the network into standard logarithmic scaling $\mathcal{O}(\ln T)$.
\item  The Ultra-Small-World phase ($\alpha < 0.5$): Because the theoretical scale-free exponent drops below $\gamma = 3$, the preferential hubs condense the network so efficiently that the path length transitions into a sub-logarithmic scaled regime $\mathcal{O}\left(\frac{\ln T}{\ln(\ln T)}\right)$.
\end{enumerate}

\begin{figure}
\centering
\noindent\includegraphics{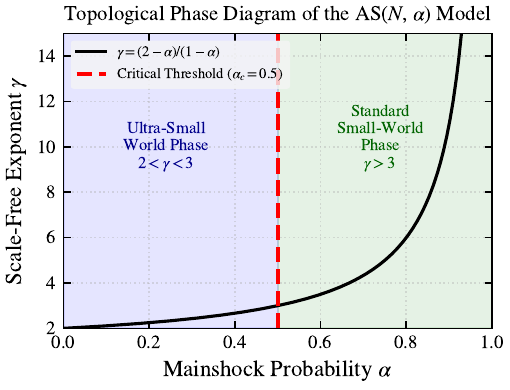}
\caption{Topological phase diagram demonstrating the $\alpha_c = 0.5$ critical threshold. The theoretical scale-free exponent $\gamma = (2-\alpha)/(1-\alpha)$ is plotted against the mainshock parameter. The model exhibits a regime change. For $\alpha \ge 0.5$, the uniform mainshocks prevent hub monopolization, giving rise to a standard small-world phase ($\gamma \ge 3$). For $\alpha < 0.5$, the preferential returns contract the network efficiently that it crosses into an ultra-small-world phase ($2 < \gamma < 3$).}
\label{phase_diagram}
\end{figure}

These two topological regimes, alongside the critical threshold separating them, are visually summarized in the phase diagram in Figure \ref{phase_diagram}. To empirically observe this transition, we simulated the network growth logarithmically from $T=10^2$ to $T=10^5$. At each temporal step, we isolated the Largest Connected Component (LCC) of the active subgraph. The average path length $\langle l \rangle$ was estimated by randomly sampling the shortest paths between 10,000 distinct pairs of active vertices. The results, illustrated in Figure \ref{Avglength}, provide empirical confirmation of the topological derivations.

For $\alpha \ge 0.5$, the data exhibits a linear relationship against the logarithmic $T$-axis. This visually confirms the standard small-world property and shows that the topological distance between any two active cells scales at $\mathcal{O}(\ln T)$ when uniform mainshocks are present at high rates. The vertical stratification of the plotted curves ($\langle l \rangle_{0.1} < \langle l \rangle_{0.5} < \langle l \rangle_{0.8}$) validates our stochastic bounding argument. Increasing the preferential return probability $(1-\alpha)$ increases the formation rate of topological shortcuts through hubs while contracting the network diameter.
As predicted, the regime dominated by spatial memory ($\alpha = 0.1$) deviates from standard logarithmic growth. The empirical path length remains flat, growing at a sub-logarithmic rate. This captures the transition into the `ultra-small-world' regime where $\langle l \rangle \sim \mathcal{O}\left(\frac{\ln T}{\ln(\ln T)}\right)$.

\begin{figure}[H]
\centering
\noindent\includegraphics{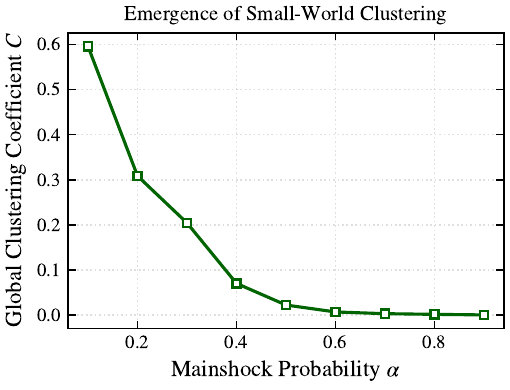}
\caption{
Average global clustering coefficient $C$ as a function of the mainshock probability $\alpha$. As the network enters the ultra-small-world phase ($\alpha < 0.5$), the dense concentration of aftershocks around ergodic hubs generates the high clustering characteristic of fault networks.
}
\label{clustering}
\end{figure}

To complete the formal classification of the $AS(N,\alpha)$ model as a small-world network, we must also consider the emergence of localized clustering. The classical Watts-Strogatz framework dictates that small-world topologies exhibit not only logarithmic path lengths but also elevated clustering coefficients compared to pure random graphs. By computationally evaluating the average global clustering coefficient $C$ across the parameter space, we observe a regime shift mirroring our path-length derivations, as plotted in Figure $\ref{clustering}$.

\begin{figure}[H]
\centering
\noindent\includegraphics{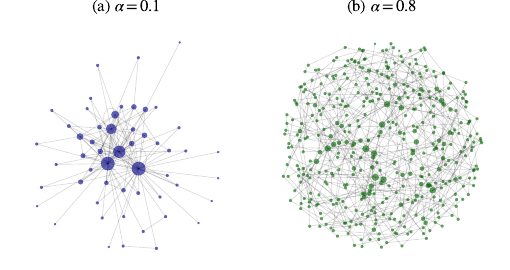}
\caption{Topological snapshots of the active $AS(N,\alpha)$ subgraph at $T=500$. (a) In the ultra-small-world phase ($\alpha=0.1$), the network is collapsed around ergodic hubs and pull the majority of peripheral nodes within a single step of the center. (b) In the standard small-world phase ($\alpha=0.8$), frequent uniform mainshocks shatter the structural dominance of the hubs. This results in a decentralized topology characteristic of classical random graphs.}
\label{Topological}
\end{figure}

As the aftershock probability $(1-\alpha)$ increases, the preferential return mechanism frequently forces consecutive events to attach to the same highly-connected hubs. Consequently, the ultra-small-world phase ($\alpha < 0.5$) generates massive global clustering coefficients. This closely replicates the dense topological clustering originally observed in Abe and Suzuki's empirical California seismicity datasets \cite{AbeSuzuki2004} and later corroborated by independent analyses of the California fault system \cite{jimenez2008small}. In empirical studies of earthquake networks, temporal null models are often employed to demonstrate that high clustering is driven by time-ordered, causal preferential attachment \citep{BaiesiPaczuski2004}. However, we must distinguish the theoretical $AS(N,\alpha)$ framework from these continuous-time empirical models. As established before, under the adiabatic limit, the generative sequence operates as an independent and identically distributed (i.i.d.) random process where transition probabilities are independent of the immediate previous state. Consequently, applying a temporal shuffle to the $AS(N,\alpha)$ sequence provides no topological collapse, and the global clustering coefficient remains identical. This confirms a crucial mathematical property of the model: the large clustering observed in the ultra-small-world phase ($\alpha < 0.5$) is not a statistical artifact of short-term causal memory, but rather a deterministic consequence of the spatial stationary distribution. The model demonstrates that the topological presence of heavy-tailed ergodic hubs alone is sufficient to force dense clustering and provides a time-independent baseline for fault network topology. A visual representation of the active subgraph operating in both the ultra-small-world and standard small-world phases are shown in Figure $\ref{Topological}$.

\begin{figure}[H]
\centering
\noindent\includegraphics[width=0.9\textwidth]{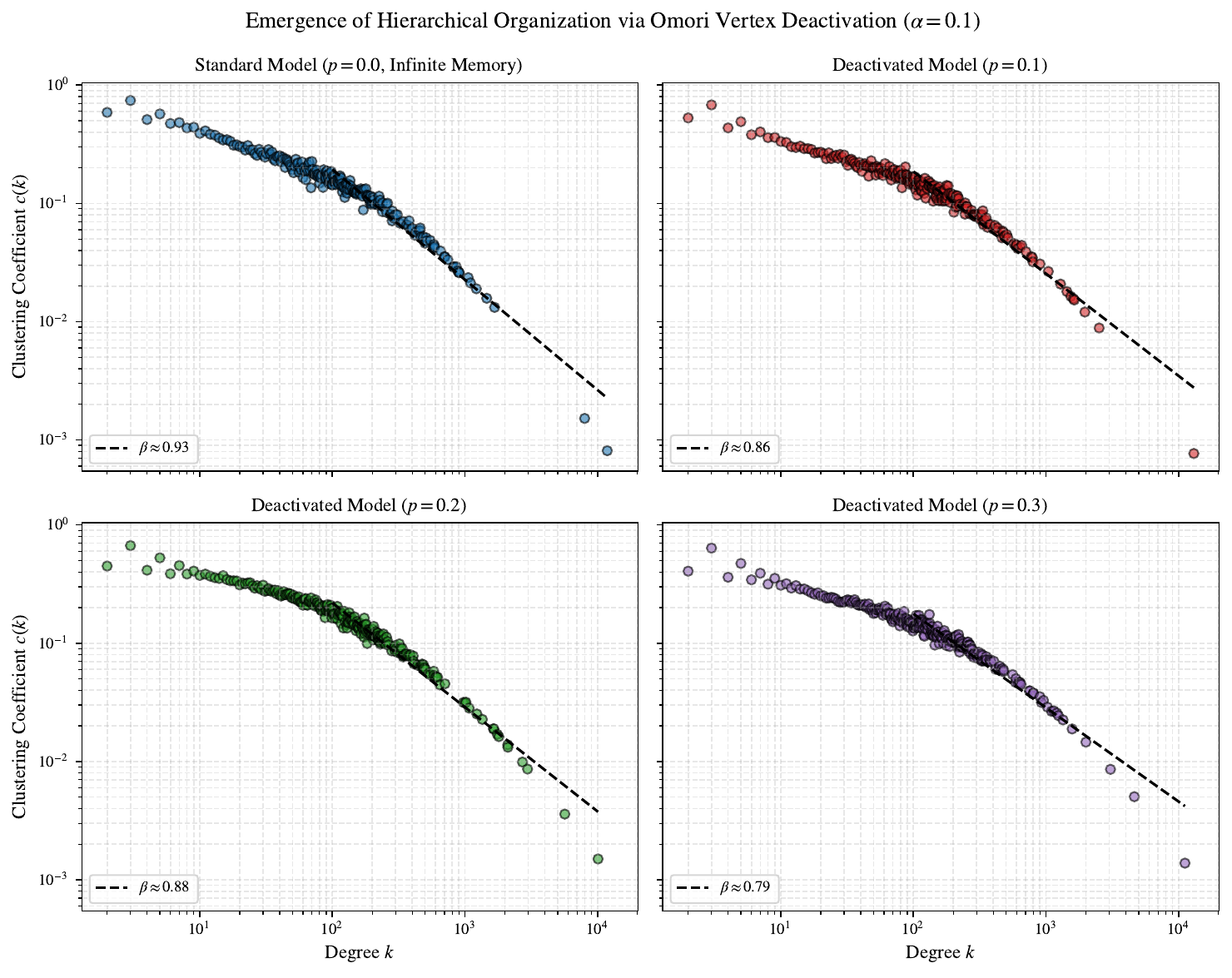}
\caption{
Hierarchical scaling via Omori-type vertex deactivation in the ultra-small-world regime ($\alpha=0.1$). The clustering coefficient $c(k)$ shows a power-law decay ($c(k) \sim k^{-\beta}$) with respect to connectivity $k$. While the unconstrained standard model ($p=0.0$, top-left) shows a steeper hierarchical structure ($\beta \approx 0.93$), introducing a time-dependent stress release kernel slowly modulates the topology. As the Omori decay exponent $p$ increases, the preferential pull of massive topological hubs fades and shifts the scaling exponent lower.
}
\label{Deactivation}
\end{figure}

\section{Hierarchical Organization and Vertex Deactivation}
One limitation of the $AS(N,\alpha)$ as established here concerns the fact that it assumes an infinite memory where active hubs permanently retain their preferential pull. It has been shown that empirical earthquake networks are not of the Barabási-Albert type because they are hierarchically organized \cite{abe2006complex} while the 
the Barabási-Albert model does not sustain hierarchical organization \cite{ravasz2003hierarchical}. For earthquake networks, the local clustering coefficient $c(k)$ is not relatively constant for high-degree nodes. Instead, it decays as a power law with respect to the connectivity $k$ and scales as $c(k) \sim k^{-\beta}$.
The physical mechanism driving this hierarchical structure is linked to localized stress relaxation. Following a major event, aftershocks display a repeated tendency to return to the specific vertex cell containing the mainshock and transform that cell into a highly connected topological hub. Nevertheless, this localized cascade is not infinite. The sequential triggering process physically releases the remaining stress energy stored within the localized cell, and over time, this should subsequently and slowly deactivate the hub. To capture this phenomenon, we incorporate the mechanism of vertex deactivation introduced by Klemm and Eguíluz \citep{klemm2002growing}. This ensures that as time goes on and the network grows, some vertices will deactivate and therefore not acquire new edges.

By incorporating vertex deactivation driven by stress release, the mainshock parameter $\alpha$ now shifts from a static probabilistic ratio into a parameter with a slow time-dependence, $\alpha(t)$. This can be reconciled with our time-independent formulation by generalizing the continuous degree evolution equation established in equation (\ref{eq:4degree}). Let $\Phi(t, t_i)$ represent the Omori decay kernel that maps the remaining stress energy of a hub initially activated at time $t_i$. 
The generalized non-equilibrium mean-field equation is then given by
\beq
\frac{\partial k_i}{\partial t} = (1-\alpha(t)) \frac{k_i(t)}{t} \Phi(t, t_i).
\eeq
Under this generalized regime, once the localized stress energy of a major fault is depleted (i.e $\Phi \to 0$), the preferential attachment mechanism is suppressed at that specific vertex. This slow deactivation physically freezes the hub and forces subsequent temporal connections to form at other vertices. This prevents the monopolization of a few ultra-hubs and generates the hierarchical clustering scaling $c(k) \sim k^{-\beta}$ observed in empirical networks.
The time-independent $AS(N,\alpha)$ framework derived earlier without the vertex deactivation mechanism constitutes the limit of this generalized equation. As the physical stress deactivation rate approaches zero, meaning that fault lines retain their stress memory indefinitely ($\Phi(t, t_i) \to 1$ and $\alpha(t) \to \alpha$), the hierarchical evolution reduces back to our continuous limit in equation (\ref{eq:4degree}).

We simulated the network at $\alpha=0.1$ using a continuous stress-release deactivation kernel modeled after Omori's law.
Because the transition probabilities between adjacent low-degree nodes in the unconstrained $AS(N,\alpha)$ model are sparse, the baseline generative sequence already embeds a hierarchical clustering topology. As shown in the top left panel of Figure \ref{Deactivation}, the infinite-memory standard model ($p=0.0$) exhibits a power-law decay in the local clustering coefficient with an exponent of $\beta \approx 0.93$. Nevertheless, to capture the finite physical capacity of empirical faults, we incorporated the generalized Omori temporal decay kernel $\Phi(t, t_i) = (t - t_i + 1)^{-p}$ into the generative sequence. The remaining panels of Figure \ref{Deactivation} show the topological effect of this slow time-dependent stress release. By systematically increasing the Omori exponent $p$, we observe that the network preserves its hierarchical structure while the temporal deactivation slowly modulates the scaling exponent $\beta$. As the decay rate increases from $p=0.1$ to $p=0.3$, the hierarchical scaling shifts from $\beta \approx 0.86$ to $\beta \approx 0.79$. This shows that integrating a continuous slow stress-release constraint, inspired from the finite-memory constraint of empirical faults, prevents the monopolization of massive hubs and replicates the hierarchical scaling ($c(k) \sim k^{-\beta}$) empirically observed across different real-world seismic zones.

\begin{figure}
\centering
\noindent\includegraphics{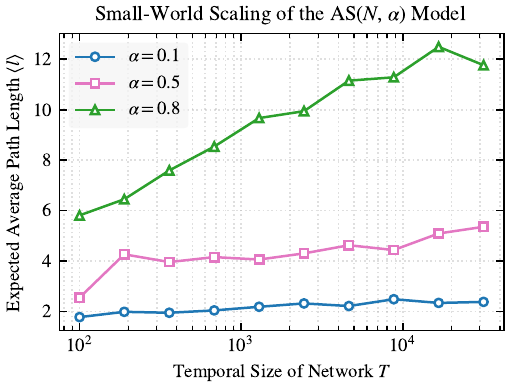}
\caption{
Expected average path length scaling across different phases. The expected average path length $\langle l \rangle$ is plotted against the logarithmic temporal size of the network ($T$) up to $10^5$ events. For $\alpha \ge 0.5$, the distance scales at $\mathcal{O}(\ln T)$. However, the ultra-small-world regime ($\alpha=0.1$) deviates into a sub-logarithmic bound $\mathcal{O}(\ln T / \ln(\ln T))$.
}
\label{Avglength}
\end{figure}

\section{Conclusion}
In this paper, we have formulated the $AS(N,\alpha)$ model as an attempt to translate the continuous spatiotemporal dynamics of seismicity into a non-equilibrium complex network. By reducing the physical mechanics of spontaneous mainshocks and preferential aftershocks into a single stochastic parameter $\alpha$, we established a theoretical baseline for the macroscopic architecture of tectonic fault networks.

Our analysis reveals that this hybrid dynamic is seemingly sufficient to generate the complex topologies empirically observed in earthquake data. Moreover, we identified a topological regime shift governed by this stochastic ratio. When uniform mainshocks dominate ($\alpha \ge 0.5$), the network exhibits standard small-world logarithmic scaling. Conversely, when preferential aftershocks dominate ($\alpha < 0.5$), the system's strong topological memory compressed the network into an ultra-small-world regime characterized by sub-logarithmic path lengths. Furthermore, we demonstrated that the underlying event sequence acts as a quasi-stationary Markov chain and showed that this topological memory inherently generates the characteristic `ergodic hubs' that define active fault lines. To reconcile the model with the temporal decay of Omori's law and address the infinite memory limitation, we introduced a vertex deactivation mechanism that replicates the slow release of stress over time and showed that the model reproduces the hierarchical clustering scaling of seismic networks.

To maintain analytical tractability and derive macroscopic bounds, this study has treated the generative parameter $\alpha$ mostly as a temporal constant. In reality, fault systems undergo dynamic seismic cycles where the ratio of background to triggered seismicity fluctuates.

By deliberately stripping away these geometric embeddings, the $AS(N,\alpha)$ model provides closed-form topological solutions. This framework establishes that the complex, scale-free, and small-world phenomena of earthquake networks can be replicated to some limited extent by some underlying stochastic ratio.

\bibliographystyle{unsrt}
\bibliography{references}

\appendix
\section*{Appendix}
\section{Ergodicity and Global Balance}
In Section 4, we established that under the adiabatic limit, the generative sequence of the $AS(N,\alpha)$ model behaves as a quasi-stationary Markov chain that inherently generates `ergodic hubs'. Here, we prove the irreducibility, aperiodicity, and global balance of the chain.

\bt
(The Ergodic Hub) Given a quasi-stationary $AS(N, \alpha)$ network at time $T$, the stochastic sequence of events $X_t$ is ergodic. Its unique stationary distribution $\pi$ is skewed toward high-degree vertices and is defined by
\beq 
\pi_v = \frac{\alpha}{N} + (1 - \alpha) \frac{k_v(T)}{2T}.
\eeq
The expected return time to a scale-free hub is orders of magnitude shorter than the return time to a peripheral vertex and generates `ergodic hubs'.
\et

\bp
To prove the existence of the unique stationary distribution $\pi$, we must show that the Markov chain is both irreducible and aperiodic, and that $\pi$ satisfies the global balance equation $\pi \mathbf{P} = \pi$.
\begin{enumerate}
\item Ergodicity (Irreducibility and Aperiodicity): Because $\alpha > 0$, the uniform mainshock mechanism ensures that $P_{uv} \ge \frac{\alpha}{N} > 0$ for all $u, v \in V$. Thus, every vertex is reachable from every other vertex in a single step. This positivity guarantees the chain is irreducible. Furthermore, since $P_{vv} > 0$ (self-transitions are possible), the chain is aperiodic. By the Ergodic Theorem for finite Markov chains, a unique stationary distribution $\pi$ exists.
\item The Stationary Distribution: We seek the vector $\pi$ such that $\sum_{u \in V} \pi_u P_{uv} = \pi_v$.
Substituting our transition probability $P_{uv}$ gives
\beq \sum_{u \in V} \pi_u \left( \frac{\alpha}{N} + (1 - \alpha) \frac{k_v(T)}{2T} \right) = \pi_v. \eeq
Because the term inside the parenthesis is independent of the summation index $u$, we can factor it out
\beq \left( \frac{\alpha}{N} + (1 - \alpha) \frac{k_v(T)}{2T} \right) \sum_{u \in V} \pi_u = \pi_v. \eeq
By the definition of a probability distribution, $\sum_{u \in V} \pi_u = 1$. Therefore, the equation resolves to
\beq \pi_v = \frac{\alpha}{N} + (1 - \alpha) \frac{k_v(T)}{2T}. \eeq
\item Expected Return Time: By Kac's Lemma, the expected number of steps for the sequence to return to a vertex $v$, denoted as $\mathbb{E}[\tau_v]$, is the inverse of the stationary probability. Therefore,
\beq \mathbb{E}[\tau_v] = \frac{1}{\pi_v} = \left( \frac{\alpha}{N} + (1 - \alpha) \frac{k_v(T)}{2T} \right)^{-1}. \eeq
This completes the proof.
\end{enumerate}
\ep

\begin{lemma}
(Geometric Return Intervals) In the quasi-stationary limit, because the transition probabilities are independent of the current state, the number of steps $\tau_{v}$ between consecutive events at vertex $v$ follows a geometric distribution with success probability $\pi_{v}$. The variance of the return time is given by
\beq Var(\tau_{v}) = \frac{1-\pi_{v}}{\pi_{v}^{2}}. \eeq
\end{lemma}
\bp
Under the adiabatic limit at time $T$, the macroscopic degrees $k_{v}(T)$ remain effectively constant. Therefore, the transition probability to any vertex $v$ is independent of the previous state $u$ and acts as an independent and identically distributed (i.i.d.) random variable at each microscopic time step
\beq P(X_{t} = v) = \pi_{v} = \frac{\alpha}{N} + (1-\alpha)\frac{k_{v}(T)}{2T}. \eeq
The return time $\tau_{v}$ is defined as the number of discrete steps until vertex $v$ is selected again. Because the sequence of events is i.i.d., the process perfectly maps to a sequence of independent Bernoulli trials where a `success' is defined as selecting vertex $v$ (with probability $\pi_{v}$) and a `failure' is selecting any other vertex in the network (with probability $1-\pi_{v}$). The probability that exactly $k$ steps are required to return to $v$ is the probability of $k-1$ consecutive failures followed by a single success
\beq P(\tau_{v} = k) = (1-\pi_{v})^{k-1}\pi_{v}. \eeq
This is the definition of a geometric distribution. By the standard properties of geometric distributions, the expected value is $\mathbb{E}[\tau_{v}] = \frac{1}{\pi_{v}}$ (confirming Kac's Lemma from Theorem 1), and the variance is given by
\beq Var(\tau_{v}) = \frac{1-\pi_{v}}{\pi_{v}^{2}}. \eeq
This completes the proof.
\ep

Because $k_v(T)$ follows a heavy-tailed power-law distribution, a small fraction of vertices (the `hubs') possess degrees where $k_v(T) \sim \mathcal{O}(T)$. For these hubs, $\pi_v$ is very large, making $\mathbb{E}[\tau_v]$ incredibly short. The sequence rapidly and repeatedly transitions into these hubs (aftershock cascades) \citep{Utsu1995}. Conversely, for a peripheral vertex where $k_v \sim \mathcal{O}(1)$, the return time is dominated by the uniform mainshock rate $N/\alpha$, meaning the sequence will rarely visit it. This proves the model's capacity to generate the spatial memory characteristic of tectonic fault lines.

\section{Heuristic Bounding of the Expected Path Length}
In Section V, we demonstrated that the $AS(N,\alpha)$ network undergoes a topological regime shift by collapsing as the aftershock probability $(1-\alpha)$ increases. To formalize this, we present the heuristic stochastic bounding argument comparing the linear superposition of our generative mechanisms to well-understood asymptotic limits.
\begin{lemma}
(Monotonicity of Topological Distance) Let $G_{T}(\alpha_1)$ and $G_{T}(\alpha_2)$ be two $AS$ graphs generated at time $T$. If $\alpha_1 < \alpha_2$, the expected average path length is stochastically dominated such that 
\beq \langle l \rangle_{\alpha_1} < \langle l \rangle_{\alpha_2}. \eeq
\end{lemma}

\bp
The generative mechanism of the $AS(N,\alpha)$ model is a linear superposition of two processes: a uniform random selection occurring with probability $\alpha$, and a degree-based preferential return occurring with probability $1-\alpha$. Let's assume that two networks are generated with parameters $\alpha_1$ and $\alpha_2$ such that $\alpha_1 < \alpha_2$. The probability of preferential return is greater for the first network i.e  $(1-\alpha_1) > (1-\alpha_2)$.
By definition, the preferential return mechanism disproportionately attaches new edges to vertices with already high degrees (the `hubs'). Because hubs possess high in-between centrality, they act as topological bridges connecting peripheral branches of the network. Therefore, every occurrence of a preferential return creates an efficient topological `shortcut' across the active subgraph.
Because $G_{T}(\alpha_1)$ experiences a stochastically higher rate of preferential returns than $G_{T}(\alpha_2)$, it generates a greater number of hub-centric shortcuts over $T$ steps. Through stochastic coupling, a network with a stochastically greater density of hub-connections will exhibit a compressed diameter. Thus, the expected average path length of the active subgraph is stochastically dominated
\beq \langle l \rangle_{\alpha_1} < \langle l \rangle_{\alpha_2}. \eeq
This completes the proof.
\ep

\begin{figure}
\centering
\noindent\includegraphics{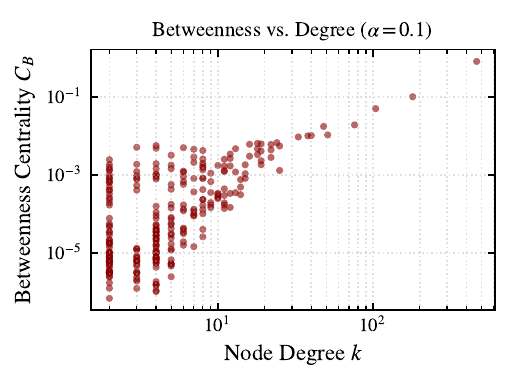}
\caption{
Betweenness centrality is plotted against node degree on logarithmic axes for $\alpha=0.1$ at $T=5,000$. The non-linear scaling demonstrates that preferential returns route the network's shortest paths through scale-free hubs and compress the network diameter.
}
\label{Betweenness}
\end{figure}

To empirically validate the assumption that high-degree hubs act as efficient topological shortcuts, we computed the normalized betweenness centrality ($C_B$) for the active subgraph. Due to the $\mathcal{O}(|V||E|)$ computational complexity of exact betweenness calculations, the network was evaluated at a temporal snapshot of $T=5,000$ for the ultra-small-world regime ($\alpha=0.1$). Figure \ref{Betweenness} shows the results that confirm that higher degree hubs create shortcuts.

\bt
(The Small-World Property) For an $AS(N, \alpha)$ network generated over time $T$ in the sparse spatial regime ($N \gg T$), the expected average path length $\langle l \rangle$ and the network diameter $d(G)$ both scale by a bound of $\mathcal{O}(\ln T)$ for all $\alpha \in (0, 1)$. In particular, the presence of preferential return guarantees that the diameter is asymptotically smaller than that of a pure random graph of the same size.
\et

\bp
We provide a heuristic argument to bound for the $AS(N,\alpha)$ generative mechanism by comparing it against two well-understood asymptotic limits. The $AS(N, \alpha)$ generative mechanism between two well-understood asymptotic limits. Let $G_T(\alpha)$ denote an $AS$ graph generated at time $T$ with mainshock parameter $\alpha$. The transition probability governing edge formation is given by 
\beq 
P(X_t = v) = \alpha \left( \frac{1}{N} \right) + (1 - \alpha) \left( \frac{k_v(t-1)}{2(t-2)} \right).
\eeq
We analyze both the upper and lower bounds before invoking the bounding argument.
\begin{itemize}
\item Upper Bound (The uniform random limit, $\alpha \to 1$) \\
As $\alpha \to 1$, the preferential return mechanism vanishes. The generative sequence becomes a pure random walk with uniform teleports and is topologically equivalent to a random tree (or a sparse Erdős-Rényi graph). Using a result in random graph theory for sparse homogeneous random networks \cite{ErdosRenyi1959}, the average path length scales logarithmically with the number of active vertices, $|V_{active}| \approx T$
\beq\langle l \rangle_{\alpha \to 1} \sim \mathcal{O}(\ln T)\eeq
\item Lower Bound (The preferential attachment limit, $\alpha \to 0$)\\ 
As $\alpha \to 0$, the uniform mainshock mechanism vanishes. The network follows degree-based preferential attachment. From Theorem 1, we know that as $\alpha \to 0$, the scale-free exponent $\gamma \to 2$. For scale-free networks with $2 < \gamma < 3$, the network exhibits an `ultra-small-world' property, where the hubs compress the network efficiently that the path length scales sub-logarithmically \cite{cohen2003scale} as
\beq 
\langle l \rangle_{\alpha \to 0} \sim \mathcal{O} \left( \frac{\ln T}{\ln(\ln T)} \right).
\eeq
\item The Bounding Argument: For any intermediate parameter $0 < \alpha < 1$, the probability mechanism of $G_T(\alpha)$ is a linear superposition of the random mechanism and the preferential mechanism.
Because the preferential return probability $(1 - \alpha)$ increases the likelihood of edges forming attached to high-degree hubs, it decreases the topological distance between arbitrary subgraphs compared to a pure random graph. Every time the sequence `returns' to a hub, it creates a topological shortcut across the network. Therefore, the diameter of the $AS(N, \alpha)$ graph is stochastically dominated by the uniform random limit and gives the bound
\beq 
\mathcal{O} \left( \frac{\ln T}{\ln(\ln T)} \right) \le \langle l \rangle_{AS} \le \mathcal{O}(\ln T).
\eeq
This completes the proof.
\end{itemize}
\ep

Therefore, the $AS(N, \alpha)$ model satisfies the small-world property observed in empirical seismological networks.

\begin{corollary}
(The Ultra-Small Regime Shift) The $AS(N,\alpha)$ network exhibits an asymptotic topological crossover. For mainshock probabilities $\alpha < 0.5$, the scale-free exponent is bound by $2 < \gamma < 3$ and guarantees that the network operates in the ultra-small-world regime where $\langle l \rangle \sim \mathcal{O}\left(\frac{\ln T}{\ln(\ln T)}\right)$. For $\alpha \ge 0.5$, the network relaxes into standard small-world scaling $\mathcal{O}(\ln T)$.
\end{corollary}

\end{document}